\documentclass[a4paper,11pt]{article}
\pdfoutput=1

\usepackage{jheppub}
\usepackage[T1]{fontenc}
\usepackage{amsmath,amssymb,physics}

\title{\boldmath Baryon Number Generation from Dilaton-Skyrmion Dynamics:\\ A Proof-of-Principle Study}

\author[a,1]{Xin-Ru Wang,}
\author[a,2]{Shinya Matsuzaki}

\affiliation[a]{Center for Theoretical Physics and College of Physics, Jilin University,\\Changchun, 130012, China}

\emailAdd{wxr21@mails.jlu.edu.cn}
\emailAdd{synya@jlu.edu.cn}

\abstract{
We propose a mechanism for baryon number generation in a scale-invariant Skyrme model with a dilaton, identified with a sigma meson which is formed as the quark-bilinear in terms of the underlying QCD-like theory. An initial displacement of the dilaton from its minimum, assumed to be provided by a supercooled chiral phase transition, triggers its dynamical evolution. The time evolution of the dilaton makes the boundary condition of the pion field time-dependent, and the flux through the boundary violates the conservation of the topological baryon number, without invoking any additional baryon-number-violating operator. The CP violation is supplied by a chiral chemical potential, which can be present as a \(P\)-odd background in the chiral phase transition epoch. Because of its topological nature, the generated asymmetry is not subject to washout once the dilaton evolution stops. The formalism is formulated in terms of dimensionless quantities and depends only on dimensionless ratios of masses and couplings, so it applies to any strongly coupled gauge theory with a skyrmion-like soliton, from QCD to TeV-scale or even higher-scale theories. The yield for the QCD benchmark is predicted to be $\sim 10^{-12} - 10^{-9}$, or less depending on the initial displacement of the dilaton consistently with the reheating back to the normal QCD thermal history. A full numerical treatment is needed to pin down the precise value.
}

\begin{document}
\maketitle
\flushbottom

\section{Introduction}
\label{sec:intro}

The energy budget of the present universe is dominated by two unknown components: dark matter and dark energy. The baryonic component, although subdominant, has been precisely measured, with the baryon asymmetry of the universe inferred to be $Y_B = n_B/s \sim 6 \times 10^{-10}$~\cite{Planck:2015fie,Cyburt:2015mya,Planck:2018vyg}. Accounting for the baryon asymmetry remains one of the central challenges of modern cosmology.

The baryon asymmetry requires physics beyond the Standard Model (SM) satisfying Sakharov's criteria~\cite{Sakharov:1967dj}: baryon number violation, C and CP violation, and out-of-equilibrium conditions. Conventionally, the out-of-equilibrium condition is realized either through the decay of a heavy particle or through a cosmological phase transition. 
Alternatively, it can also be realized by a dynamical and nonadiabatic time evolution of the vacuum, a scenario known as preheating~\cite{Dolgov:1989us,Traschen:1990sw,Kofman:1994rk,Shtanov:1994ce,Kofman:1997yn} (for reviews, see, e.g.,~\cite{Kofman:1997yn,Amin:2014eta,Lozanov:2019jxc}). In the conventional preheating picture, however, the baryon number violation is provided by an additional operator or sector, the origin of which lies outside the preheating system. It would be more economical, and more predictive, if the same setup that provides the out-of-equilibrium condition also achieves the effective violation of the stability of the baryon number. 

In this paper, we propose such a mechanism as a proof-of-principle study. The baryon number is generated through the time-dependent dynamics of a topological soliton, a skyrmion, driven by the time evolution of a background dilaton field. The primary target is the baryon asymmetry of the universe, generated by the QCD skyrmion and the QCD sigma-dilaton. 

The skyrmion is a coherent configuration of the pion field carrying the conserved baryon number that, in the quark picture, is carried by protons and neutrons. The identification is topological: the winding number of the pion field is an integer, identified with the baryon number of the underlying QCD-like theory~\cite{Skyrme:1962vh,Adkins:1983ya,Witten:1983tw}. The quark and skyrmion pictures are two descriptions of the same low-energy physics, so the winding number is the same conserved charge that Big Bang Nucleosynthesis (BBN) and the cosmic microwave background measure.

The key observation is that the topological baryon current of the Skyrme model is locally conserved, but the winding number of a time-dependent configuration is not a topological invariant. If the background scalar field that controls the pion sector evolves in time, it makes the boundary condition of the pion field time-dependent, and the flux through the boundary violates the conservation of the winding number. The preheating dynamics itself thus provides the out-of-equilibrium condition and the dynamic violation of topological stability, with no additional baryon-number-violating operator. A distinctive feature is that the generated baryon number is not subject to washout: the $B$-violation is topological, and it is switched off once the time evolution of the background stops, so the generated $B$ is frozen in. This is in contrast to conventional baryogenesis scenarios, where the $B$-violating operator is present throughout and can mediate washout.

The presently proposed mechanism requires an initial displacement of the dilaton field from its minima, which we take to be provided by a supercooled chiral phase transition. In a strongly coupled gauge theory with a first-order chiral phase transition, a chiral order parameter, like a sigma meson field, can be trapped at the origin by the thermal potential, so that the universe remains in the chirally symmetric phase well below the (pseudo)critical temperature.  
The supercooled chiral transition invoked here, and the resulting initial displacements, have been discussed in Refs.~\cite{Wang:2022ygk,Wang:2024tda} in the context of a dark QCD sector coupled to QCD.

In any QCD-like theory with chiral symmetry breaking, the quark-bilinear sigma $\sigma \sim \bar{q}q$ is the chiral partner of the pion and can be re-parametrized via polar decomposition into the chiral-singlet radial component of the chiral field, i.e.\ a dilaton~\cite{Matsuzaki:2016iyq,Yamawaki:2018jvy,Yamawaki:2016qux}. This dilaton couples to the pions through the pion kinetic and mass terms. The time evolution of the dilaton makes the boundary condition of the pion field time-dependent, and the flux through the boundary violates the conservation of the topological baryon number.

The time-dependent boundary mechanism supplies the $B$-violation, but by itself does not distinguish a skyrmion from an anti-skyrmion. In the hedgehog ansatz the sign of the baryon number is carried by the core value of the profile function, $F(0)=\pm\pi$, while the boundary value is $F(\infty)=0$ for both, and the boundary equation is sign-symmetric under $F\to-F$. The net asymmetry $B_{\rm net}=n_{\rm Sk}-n_{\rm anti\text{-}Sk}$ therefore requires an explicit breaking of the $F\leftrightarrow-F$ symmetry. In this paper, this breaking is supplied by the chiral chemical potential $\mu_5$~\cite{Kharzeev:2007tn,Kharzeev:2007jp,Fukushima:2008xe,Andrianov:2012hq,Andrianov:2012dj}, which is $P$-odd and present in the chiral phase transition epoch as a created chiral imbalance medium~\cite{Moore:1997im,Moore:1999fs,Bodeker:1999gx}. 
The three Sakharov conditions are then satisfied without any additional baryon-number-violating operator and without introducing a static $P$-violation.

A further consequence of the topological nature of the mechanism is that it does not predict the conventional low-energy baryon-number-violating signatures searched for in colliders and astrophysics. The mechanism generates a net $B$ by a boundary flux while the dilaton is rolling; it does not introduce a local, $B$-violating operator that could mediate processes such as neutron--antineutron oscillation or proton decay at late times. The testability of the mechanism therefore lies in cosmology and in the dark sector: the viable window requires a specific supercooling dynamics, which could be probed by the stochastic gravitational wave background from the phase transition, and the same mechanism can generate a dark baryon asymmetry that is a viable dark matter candidate.

The use of a time-dependent skyrmion configuration is not without precedent. In condensed matter physics, time-dependent and time-periodic skyrmion configurations have been studied extensively in the context of magnetic skyrmions and quantum Hall systems. For instance, analytic time-periodic configurations in the gauged Skyrme model have been constructed, in which the winding number along time-like hypersurfaces is non-vanishing~\cite{Alvarez:2017cjm,Aviles:2017hro,Canfora:2018clt}. These studies demonstrate that time-dependent skyrmion configurations are physically well-defined and can possess nontrivial topological properties that are not accessible to static configurations.

In the cosmological context, however, the situation is different. Here the time dependence is not an intrinsic property of the soliton, but is induced by the evolution of a background dilaton field. The dilaton modulates the pion sector, and its time evolution makes the boundary condition of the pion field time-dependent. This is a genuinely cosmological effect: the dilaton is not an external parameter but a dynamical field whose evolution is determined by the cosmological potential. The resulting baryon number generation is therefore a consequence of the interplay between the topological structure of the Skyrme model and the nonequilibrium dynamics of the early universe.

The paper is organized as follows. In Sec.~\ref{sec:skyrme}, we review the Skyrme model and introduce its scale-invariant extension with the dilaton. We then analyze $\mu_5$ covariantization and introduce the relevant effective operator basis. In Sec.~\ref{sec:resonance}, we derive the dilaton evolution and the master formula for the topological baryon number asymmetry is presented in Sec.~\ref{sec:master_formula}, where we finally estimate the yield with the 
$\mu_5$ induced asymmetry. 
The conclusion of the present work is given in Sec.~\ref{sec:conclusion}.

\section{The Skyrme Model and Its Scale-Invariant Extension}
\label{sec:skyrme}

In this section, we review the Skyrme model and the topological baryon current, construct its scale-invariant extension with the dilaton, and analyze the $\mu_5$-dependent $F$-odd source needed to break the $F\leftrightarrow-F$ symmetry which supplies the CP violation. 
We reformulate the theory in terms of dimensionless quantities, which makes explicit that the mechanism depends only on dimensionless ratios of masses and couplings, and is therefore applicable to any strongly coupled gauge theory with a skyrmion-like soliton.

At low-energy regime, the physics of QCD-like theories can be described by the low-lying hadron spectra including
pseudo Nambu-Goldstone bosons associated with the spontaneous breaking
of the (approximate) chiral symmetry.
No matter how many flavors the target QCD theory possesses,
the chiral manifold can in principle be
reduced to the one governed only by the lightest two flavors, up and down quarks,
by integrating out the heavier hadrons, so that we have only isotriplet
pions, plus an isosinglet scalar meson which can couple to pions.

Generically, such singlet scalar couplings including self-interactions
should be parametric, not be under control.
Perhaps, the most familiar way of introducing those scalar mesons into
the low-energy effective theory would follow the linear sigma model description,
in particular, for the sigma meson as the lightest flavor quarkonium.
However, as has been clarified in the literature~\cite{Matsuzaki:2016iyq,Yamawaki:2018jvy,Yamawaki:2016qux},
the coupling form of the sigma can always be cast into a dilatonic form
simply via a proper field redefinition, once the theory develops the chiral
broken phase.
Thus, the sigma can be viewed as pseudo dilatons associated with
the spontaneous breaking of the anomalous/approximate scale and chiral symmetries. 
This modeling constrains the coupling form, so as to satisfy the low-energy
theorem of the anomalous/approximate scale symmetry breaking,
which is to be the ``playground" for the present analysis.

\subsection{The Skyrme Model}

The Skyrme model is a low-energy effective theory of QCD in which baryons arise as topological solitons of the pion field. The pion field is described by the chiral field $U(x)$. For two-flavor QCD, $N_f = 2$, and the chiral field $U$ can be parametrized as 
\begin{equation}
U(x) = \exp\left( i \frac{\vec{\tau} \cdot \vec{\pi}(x)}{f_\pi} \right) ,
\label{eq:U_param}
\end{equation}
where $\vec{\tau}$ are the Pauli matrices, $\vec{\pi}$ is the pion field, and $f_\pi$ is the pion decay constant. 
The Skyrme Lagrangian is then written as 
\begin{equation}
\mathcal{L}_{\text{Skyrme}} = \frac{f_\pi^2}{4} \Tr[\partial_\mu U \partial^\mu U^\dagger] + \frac{1}{32 e^2} \Tr[U^\dagger \partial_\mu U, U^\dagger \partial_\nu U]^2 ,
\label{eq:skyrme_lagrangian}
\end{equation}
where $e$ is the Skyrme parameter, determined from QCD baryon spectra to be empirically $\sim 5$~\cite{Ma:2016npf}. The Skyrme term, quartic in derivatives, is necessary for the stability of the soliton, and built from the commutator of the chiral currents composed of pions, which in the meson-dominance picture arises from the exchange of the isovector $\rho$ meson.

The topological baryon current is defined as 
\begin{equation}
B^\mu = \frac{1}{24\pi^2} \epsilon^{\mu\nu\rho\sigma} \Tr[U^\dagger \partial_\nu U \, U^\dagger \partial_\rho U \, U^\dagger \partial_\sigma U] .
\label{eq:baryon_current}
\end{equation}
This current is identically conserved, $\partial_\mu B^\mu = 0$, and the baryon number is the winding number
\begin{equation}
B = \int d^3x \, B^0 = \frac{1}{24\pi^2} \int d^3x \, \epsilon^{ijk} \Tr[U^\dagger \partial_i U \, U^\dagger \partial_j U \, U^\dagger \partial_k U] .
\label{eq:winding_number}
\end{equation}
For a static configuration with a nontrivial winding number this is an integer. The baryon number $B$ is conserved only if the boundary conditions at spatial infinity are time-independent. In the presence of a time-dependent background, the change in $B$ is compensated by a flux through the boundary,
\begin{align}
\dot{B} = -\oint dS_i \, B^i,
\label{eq:B_flux_main}
\end{align}
so that the total baryon number in the full theory (even including a dilaton contribution) is conserved.

The hedgehog ansatz, used throughout this paper, is defined as 
\begin{equation}
U(r) = \exp\left( i \vec{\tau} \cdot \hat{r}\, F(r) \right) ,
\label{eq:hedgehog}
\end{equation}
where $\hat{r}$ denotes the unit vector along the $r$-direction, and $F(r)$ is the profile function satisfying $F(0) = \pi$ and $F(\infty) = 0$. 
For this ansatz the baryon number is computed to show just a surface term:  
\begin{equation}
B = \frac{2}{\pi} \int_0^\infty dr \, \sin^2 F \, \partial_r F = \frac{1}{\pi} \left[ F - \frac{1}{2} \sin 2F \right]_0^\infty .
\label{eq:baryon_number_hedgehog}
\end{equation}
Thus, the baryon number depends only on the boundary values of the profile. This property will further be exploited later in Sec.~\ref{sec:master_formula}: the bulk contributions to $B$ vanish identically at every order in the fluctuation expansion in the boundary deviation, and the leading nontrivial contribution is a boundary term, third order in $\delta F_\infty$.

The static background $F_{\rm bg}$ satisfies the spherical symmetric equation of motion derived from Eq.~\eqref{eq:skyrme_lagrangian} with the hedgehog ansatz in Eq.~\eqref{eq:hedgehog}: 
\begin{equation}
-\partial_{r}^2F_{\rm bg}-\frac{2}{r}\partial_{r}F_{\rm bg}+\frac{\sin 2F_{\rm bg}}{r^2}+  m_\pi^2\sin F_{\rm bg}=0 . 
\label{eq:bg_eom}
\end{equation} 
For the explicit solution form, in the present proof-of-study work, 
we use the standard kink approximation for the $B=1$ background profile, which has been extensively adapted as an accurate analytic profile for the skyrmion~\cite{Sutcliffe:1992bg,Battye:1996nt,Nguyen:2000md,Fortier:2008yj,Jia:2009gw,Jia:2010zu,Jia:2013kta}:
\begin{equation}
F_{\rm bg}(r) = 4\arctan\left(e^{-r/r_c}\right)\,, \qquad {\rm with } \qquad r_c \cdot f_\pi=0.2 
\label{eq:profile_approx}
\end{equation}
This profile decreases monotonically from $F_{\rm bg}=\pi$ at $r=0$ to $0$ at $r\to\infty$.

The topological number density \(B^0\) is a pseudoscalar under the discrete symmetries of the chiral field. Under parity, \(U(\vec x)\to U^\dagger(-\vec x)\), and \(B^0\) is odd; under charge conjugation, \(U\to U^T\) (transpose in flavor space), and \(B^0\) is even. The skyrmion (\(B=+1\)) and the anti-skyrmion (\(B=-1\)) are not exchanged by C alone, because \(B^0\) is C-even; they are exchanged by the anti-skyrmion conjugation, which reverses the sign of the profile function, \(F\to-F\), or equivalently by the combined operation that reverses the winding. The net baryon number of a configuration is the difference between the skyrmion and anti-skyrmion contributions, \(B=n_{\rm Sk}-n_{\rm anti-Sk}\), which is C-odd as a net quantum number because the states are exchanged by the anti-skyrmion conjugation, not because \(B^0\) is odd under C. 

In the hedgehog ansatz, the sign of \(B\) is carried by the core value of the profile function, \(F(0)=\pm\pi\); the boundary value at spatial infinity is \(F(\infty)=0\) for both the skyrmion and the anti-skyrmion. This means that any dynamics that acts only on the boundary value \(F(\infty)\), such as the boundary equation to be derived in Sec.~\ref{sec:boundary_equation} below, does not by itself distinguish \(B\) from \(\bar B\): it generates the same boundary term for both, and the net asymmetry requires an additional input that distinguishes the two. 
We will return to this point in Secs.~\ref{sec:boundary_equation} and~\ref{sec:benchmarks}, where we show that the distinction arises from the gradient terms in the equation of motion, which are odd under the anti-skyrmion conjugation and generate the net asymmetry.

\subsection{Scale-Invariant Extension with the Dilaton}

To make the dilaton coupled to the Skyrme Lagrangian, as originally done in the literature~\cite{Brown:1991kk}, we introduce a dilaton field $\chi$ so as to make the pion kinetic term scale invariant:
\begin{equation}
\mathcal{L}_{\text{SI}} = \frac{1}{4}\chi^2 \Tr[\partial_\mu U \partial^\mu U^\dagger] + \frac{1}{32 e^2} \Tr[U^\dagger \partial_\mu U, U^\dagger \partial_\nu U]^2 + \frac{1}{2} \partial_\mu \chi \partial^\mu \chi - V(\chi) ,
\label{eq:scale_invariant_lagrangian}
\end{equation}
where $\chi$ is a dimension-one field with $\langle \chi \rangle = f_\pi$ in the vacuum. The factor $\chi^2$ in front of the pion kinetic term ensures that the Lagrangian is scale invariant, which is manifest with the scale transformation: $x^\mu \to e^\alpha x^\mu$, $U \to U$ (since it is dimensionless), $\partial_\mu \to e^{-\alpha} \partial_\mu$, and $\chi \to e^{-\alpha}\chi$.

The dilaton potential takes the form
\begin{equation}
V(\chi) = \frac{m_\chi^2 f_\pi^2}{4} \left( \frac{\chi^2}{f_\pi^2} - 1 \right)^2 - f_\pi^2 m_\pi^2 \left( \frac{\chi}{f_\pi}\right)^a .
\label{eq:dilaton_potential}
\end{equation}
The first term is the scale-anomalous Mexican-hat potential, with a minimum at $\chi = f_\pi$. Its coefficient is fixed by the PCDC (Partially Conserved Dilatation Current) relation: if the dilaton alone saturates the trace anomaly, then $\langle \theta^\mu_\mu \rangle = f_\pi^2 m_\chi^2$ in the vacuum, which determines the coefficient of the quartic term. The second term, called the tadpole term, reflects the explicit breaking of chiral symmetry by the quark masses. In Eq.~\eqref{eq:dilaton_potential} we have introduced the power parameter $a$, which is to be set by the Ward-Takahashi identity for the scale symmetry [Eq.~\eqref{eq:explicit_breaking}].

The explicit chiral symmetry breaking term is introduced as~\cite{Leung:1989hw}
\begin{equation}
\mathcal{L}_{\text{explicit}} = \frac{1}{4} m_\pi^2 f_\pi^2 \left( \frac{\chi}{f_\pi} \right)^a \Tr[U^\dagger + U] ,
\label{eq:explicit_breaking}
\end{equation}
where the power parameter $a$ has been introduced as has also been seen in Eq.~\eqref{eq:dilaton_potential}. This $a$ parametrizes the scale dimension of $\chi$ when coupled to the quark bilinear operator, dictated by the overlap amplitude $\langle 0| \bar{q}q | \chi \rangle$. As originally discussed in the literature~\cite{Leung:1989hw} (in a context of almost scale-invariant technicolor), this $a$ is fixed to $(3-\gamma_m)$ when $\chi = \sigma$ exactly,
where $\gamma_m$ is the anomalous dimension of $\bar{q}q$.
This is rigorous in terms of the Ward-Takahashi identity for
the scale symmetry along with use of the original PCDC relation ($\theta_\mu^\mu(x) = f_\chi m_\chi^2 \chi(x)$) and the standard reduction formula~\cite{Bando:1986bg,Leung:1989hw,Matsuzaki:2012vc,Matsuzaki:2013eva}:
$\langle 0| \bar{q}q | \chi=\sigma \rangle = (3-\gamma_m) \langle - \bar{q}q\rangle/f_\chi$.
 In perturbative regime of QCD-like theories, $\gamma_m \sim 0$ and $a \sim 3$ due to the logarithmic running feature.
However, in the nonperturbatively infrared regime, still, we could have another
possibility featuring the deep infrared QCD nature: it has been argued recently that nonperturbative analysis based on the functional
renormalization group, like in the literature~\cite{Deur:2023dzc}, the QCD gauge coupling might possess a nontrivial infrared fixed point, which implies an almost scale invariance (to be eventually broken by the dynamical chiral symmetry breaking).
This has also been discussed and supported in works other than the functional renormalization group
analysis, motivated by addressing the QCD sigma meson as a dilaton associated with the spontaneous breaking of the approximate scale invariance~\cite{Li:2016uzn,Cata:2019edh,Zwicky:2023bzk,Zwicky:2023krx,Crewther:2020tgd,Crewther:2013vea}.
Given this recent development or a newly clarified uncertainty in QCD dynamics,
we therefore treat $a$ as an uncertain parameter of unity in the analysis below:
\begin{align}
 a = 1
 \,.
\end{align}
This coincides with the case of the conventional linear-sigma model description for the sigma field.

\subsection{Chiral Chemical Potential and Effective $F$-Odd Medium Operators}
\label{sec:mu5}

The chiral chemical potential $\mu_5$ is introduced as the time component of the isosinglet axial gauge field,
\begin{equation}
A_\mu^{(5)}=(\mu_5,0,0,0) .
\label{eq:mu5_def}
\end{equation}
It is $P$-odd ($A_0^{(5)}\to-A_0^{(5)}$), $T$-odd, and $C$-even. In the presence of this $\mu_5$, the derivative of pions can be covariantized as
\begin{equation}
D_\mu U = \partial_\mu U - 2 i A_\mu^{(5)} U ,
\label{eq:cov_deriv}
\end{equation}
where the factor of 2 reflects the axial charge of $U$. This $\mu_5$ is expected to be present during the chiral phase transition epoch in the early universe as a chiral imbalance~\cite{Moore:1997im,Moore:1999fs,Bodeker:1999gx}. In this paper we treat $\mu_5$ as a fixed background during the dilaton roll; it is frozen from the sphaleron epoch~\cite{McLerran:1990de,Moore:2010jd} or generated by the supercooled transition itself (see also~\cite{Jiang:2025ofd} for the discussion on the $\mu_5$ time dependence during the cosmological chiral phase transition).

The chiral-imbalanced plasma is supposed to be developed with four-velocity $u^\mu$ and $a^\mu=\mu_5 u^\mu$, a moving/rolling thin wall, and dilaton gradients $\partial_\mu \chi$. Integrating out plasma degrees of freedom in this nonequilibrium, spatially inhomogeneous background can in principle generate local effective terms in a derivative expansion that are linear in $\mu_5$, break Lorentz invariance in the plasma rest frame, and are odd under $F\to -F$. A microscopic derivation of these terms is beyond the scope of this proof-of-principle study.

A specialized condition applicable to the present scenario is that the $F$-asymmetry is generated by the local chiral-imbalanced plasma and is characterized by $u^\mu$, without an independent oriented wall-normal bias. Defining
\begin{equation}
X_u \equiv u^\mu \partial_\mu F, \qquad X_\perp^2 \equiv \left(g^{\mu\nu}-u^\mu u^\nu\right)\partial_\mu F\,\partial_\nu F ,
\label{eq:XuXperp}
\end{equation}
we have the cubic-derivative having $P$-odd and $F$-odd structures like $\sim \mu_5 X_u^3$ and $\mu_5 X_u X_\perp^2$. In the plasma rest frame $u^\mu=(1,\mathbf{0})$ and for the spherically symmetric hedgehog $F(t,r)$, we have $X_u=\dot F$ and $X_\perp^2=-(\partial_r F)^2$. 
Thus, the effective source breaking the $F$-symmetry can be reduced to the following types of operators: 
\begin{align}
\mathcal{L}_{\mu_5}^{\rm eff} =\mu_5\Bigl[
\,c_{30}\,\dot F(t,r)^{3}  
+ c_{12}\,\dot F(t,r)\,\bigl(\partial_r F(t,r)\bigr)^{2}  
\Bigr]. 
\label{eq:S_mu5_eff}
\end{align} 
Here we have omitted other cubic-derivative terms, such as $\dot F^2\,\partial_r F$ and $(\partial_r F)^3$, which correspond to structures involving an oriented normal derivative $n^\mu\partial_\mu F$ and therefore require a radial/wall-normal bias. Such terms are not forbidden in principle by the thin moving wall, but they may be suppressed in an averaged or isotropic-plasma-dominance description; Eq.~\eqref{eq:S_mu5_eff} is adopted here as this specialized, motivated basis for the present proof-of-principle estimate. 
For the dimensionless coefficients $c_{03, 12}$ we apply naive dimensional analysis (NDA): 
\begin{equation}
c_{03, 12} \sim c_{\rm NDA} \equiv \frac{1}{(4\pi)^2} . 
\label{eq:c_NDA}
\end{equation}
The size is supposed to be of the one-loop order in terms of the chiral perturbation theory~\cite{Gasser:1983yg,Gasser:1984gg}, because the operators in Eq.~\eqref{eq:S_mu5_eff} are counted as ${\cal O}(p^4)$~\footnote{
The conventional ${\cal O}(p^4)$ terms, such as the Gasser-Leutwyler's $L_{i}$ operators~\cite{Gasser:1983yg,Gasser:1984gg}, do not provide the $F$-odd terms of order linear in $\mu_5$
the hegdgehog-spherical symmetric configuration. The intrinsic parity-odd contributions from the Wess-Zumino-Witten terms~\cite{Wess:1971yu,Witten:1983tw} do not either give any of the leading order terms because of the spherical symmetry.      
}. 
This NDA would work in the order of magnitude estimate as long as 
the chiral symmetry is a good approximation to describe the pion dynamics including the dilaton.

\subsection{Dimensionless Formulation}
\label{sec:dimensionless}

We now reformulate the scale-invariant Skyrme model in terms of dimensionless quantities. This is possible because the theory has only one dimensionful scale, $f_\pi$, which sets the scale of all dimensionful quantities. By normalizing all quantities by $f_\pi$, we obtain a dimensionless theory that is independent of the absolute scale.

We define dimensionless quantities normalized by $f_\pi$ by introducing the tilde symbol, e.g. $\tilde A = A/f_\pi$ for an arbitrary dimension-one parameter $A$. The pion field \(U\) and the profile function \(F\) are dimensionless. Dividing the dimension-one Lagrangian by \(f_\pi^4\) for the potential and by \(f_\pi^2\) for the kinetic terms, the scale-invariant Skyrme Lagrangian with the explicit and \(\mu_5\)-dependent terms is cast into the dimensionless form
\begin{align}
\tilde{\mathcal{L}}
&= \frac{1}{4} \tilde\chi^2 \Tr[\partial_{\tilde{\mu}} U \partial^{\tilde{\mu}} U^\dagger] + \frac{1}{32 e^2} \Tr[U^\dagger \partial_{\tilde{\mu}} U, U^\dagger \partial_{\tilde{\nu}} U]^2
\notag\\
& + \frac{1}{2} \partial_{\tilde{\mu}} \tilde\chi \partial^{\tilde{\mu}} \tilde\chi - \tilde{V}(\tilde\chi)
+ \tilde{\mathcal{L}}_{\text{explicit}} + \mathcal{\tilde L}_{\tilde \mu_5}^{\rm eff} ,
\label{eq:dimensionless_lagrangian}
\end{align}
with
\begin{equation}
\tilde{V}(\tilde\chi) = \frac{\tilde m_\chi^2}{4} (\tilde\chi^2 - 1)^2   , \qquad
\tilde{\mathcal{L}}_{\text{explicit}} = \frac{\tilde{m}_\pi^2}{4} \tilde\chi^a \, \Tr[U^\dagger + U] ,
\label{eq:dimensionless_potential}
\end{equation}
and
\begin{equation}
\mathcal{\tilde L}_{\tilde \mu_5}^{\rm eff}=  c_{\rm NDA} \, \tilde \mu_5\Bigl[
\dot F(\tilde t,\tilde r)^{3} + \,\dot F(\tilde t,\tilde r)\,\bigl(\partial_{\tilde r} F(\tilde t,\tilde r)\bigr)^{2}  
\Bigr]. 
\label{eq:dimensionless_mu5}
\end{equation}
The baryon number is
\begin{equation}
\tilde{B}(\tilde{t}) = \frac{2}{\pi} \int_0^\infty d\tilde{r} \, \sin^2 F(\tilde{t}, \tilde{r}) \, \partial_{\tilde{r}} F(\tilde{t}, \tilde{r}) . 
\label{eq:dimensionless_baryon_number}
\end{equation}

In what follows, unless otherwise stated, all fields and masses are understood to be the dimensionless quantities.  The dimensionless formulation makes it clear that the mechanism depends only on dimensionless ratios of masses and couplings, and is therefore applicable to any strongly coupled gauge theory with a skyrmion-like soliton.

\section{Time-Dependent Dilaton Evolution}
\label{sec:resonance}

In this section, we discuss the sigma dilaton-roll dynamics, given the initial conditions from the supercooled phase transition. Throughout this section, all fields and masses are the dimensionless quantities defined in Sec.~\ref{sec:dimensionless}, and $\tilde\mu_5$ is used for the dimensionless chiral chemical potential.

From Eq.~\eqref{eq:dimensionless_lagrangian}, we find the time evolution equation of the sigma dilaton,
\begin{equation}
\partial_{\tilde{t}}^2 \tilde\chi + (3\tilde{H} + \tilde{\Gamma}_\chi) \partial_{\tilde{t}} \tilde\chi + \partial_{\tilde\chi} \tilde{V}(\tilde\chi) = 0 ,
\label{eq:chi_eom}
\end{equation}
where $\tilde{\Gamma}_\chi$ is the phenomenological decay width. The sigma dilaton is strongly coupled to pions, so its friction is of the same order as its mass, $\tilde{\Gamma}_\chi \sim \tilde{m}_\chi$. In that case Eq.~\eqref{eq:chi_eom} is dominated by the friction term, and the field undergoes a single overdamped roll,
\begin{equation}
\tilde{\Gamma}_\chi \partial_{\tilde{t}} \tilde\chi + \partial_{\tilde\chi} \tilde{V}(\tilde\chi) \approx 0 .
\label{eq:chi_overdamped}
\end{equation}
The solution is a monotonic roll from $1+\delta\tilde\chi_0$ to the minimum at 1, with no coherent oscillations, on the time scale $1/\tilde\Gamma_\chi\sim1/\tilde m_\chi$.

\subsection{Setting Initial Conditions from the Supercooled Phase Transition}
\label{sec:fluctuations}

The presently proposed mechanism requires an initial displacement of the dilaton from its minimum, which we take to be provided by a supercooled chiral phase transition. 
The dilaton is trapped in the symmetric phase and then tunnels to the broken phase. The initial condition is set by the tunneling exit. 
Then the interaction of the bubble wall with the surrounding plasma generates corrections to the dilaton dynamics after the tunneling out. Below we discuss two possible effects on the dilaton displacement from the plasma.

\begin{itemize} 

\item{\it A tadpole term for the dilaton.} 
The inhomogeneous plasma breaks the translational invariance of the bubble wall and can induce a linear term in the effective potential for the dilaton zero mode,
\begin{equation}
\Delta V_{\text{tadpole}}(\tilde\chi) = - j_\sigma\,(\tilde\chi - 1) ,
\label{eq:tadpole}
\end{equation}
where the source $j_\sigma$ is the susceptibility of the plasma free energy to the dilaton direction. This tadpole term displaces the dilaton from its vacuum expectation value and provides the initial displacement $\delta\tilde\chi_0$.

\item{\it An effective friction for the dilaton.} 
The interaction of the dilaton with the inhomogeneous plasma generates a friction term,
\begin{equation}
\Delta \mathcal{L}_{\text{friction}} = - \gamma_{\text{plasma}} \tilde\chi \partial_{\tilde{t}} \tilde\chi ,
\label{eq:friction}
\end{equation}
where $\gamma_{\text{plasma}}$ is the plasma-induced friction coefficient. This friction is in addition to the decay width $\tilde{\Gamma}_\chi$ and provides the dominant damping mechanism for the roll in the early stages.

\end{itemize}

These two corrections are the dominant effects of the inhomogeneity; once they are incorporated, the residual inhomogeneity is subdominant and the system can be treated as spherically symmetric around the bubble center.

In the present proof-of-study, we disregard the plasma induced friction, so that 
the initial velocity of the dilaton is set to 0, i.e., $\partial_{\tilde{t}} \tilde\chi(\tilde{t}=0) = 0$. 
We thus parametrize the initial condition as 
\begin{equation}
\tilde\chi(\tilde{t}=0) = 1+\delta\tilde\chi_0 , \qquad \partial_{\tilde{t}} \tilde\chi(\tilde{t}=0) = 0 ,
\label{eq:initial_conditions}
\end{equation}
where $\delta\tilde\chi_0$ is the magnitude of the initial displacement estimated in Eq.~\eqref{eq:delta_chi_estimate}. The sign convention corresponds to the tadpole $\Delta V_{\rm tadpole}=-j_\sigma(\tilde\chi-1)$ with $j_\sigma>0$, which pushes the dilaton above its minimum.

The magnitude of $j_\sigma$ in Eq.~\eqref{eq:tadpole} is fixed by the thermal average for the trace of the energy-momentum tensor, so-called the trace anomaly  
$ \langle\theta^\mu_\mu\rangle_T = \rho - 3 p$. 
The tadpole is thus parametrically written as a function of the wall temperature, $T_{\rm wall}$ as follows:   
\begin{equation}
j_\sigma(T_{\rm wall}) \sim \frac{\langle\theta^\mu_\mu\rangle_T}{f_\pi}=\frac{\rho-3p}{f_\pi}. 
\label{eq:j_sigma_T}
\end{equation} 
The displacement of the dilaton from its minimum is
\begin{equation}
\delta\tilde\chi_0 \simeq \frac{\tilde{j}_\sigma}{\tilde m_\chi^2} .
\label{eq:delta_chi_sin}
\end{equation} 
In lattice QCD~\cite{HotQCD:2014kol}, the trace anomaly has been measured to show a peak structure at $T\sim 200$ MeV: $(\rho-3p)/T^4\sim2.4$ at $T_c\sim154$ MeV and $\sim4.5$ at the peak. Below $T_c$, the trace anomaly simply drops to be smaller and smaller. 
When this lattice result is applied to the $T_{\rm wall}$ dependence of $j_\sigma$, 
in dimensionless units, it reads $\tilde j_\sigma\sim2.4\,\tilde T_{\rm wall}^4\sim19$ at $T_{\rm wall}\sim T_c$ (i.e. $\tilde{T}_{\rm wall}\sim 1.7$) and $\sim100$ at the peak ($\tilde{T}_{\rm wall} \sim 2.2$). 
Substituting Eq.~\eqref{eq:j_sigma_T} into Eq.\eqref{eq:delta_chi_sin} then gives
\begin{equation}
\delta\tilde\chi_0  
\sim 0.65 (3.4) \times \left( \frac{5.4}{\tilde{m}_\chi}  \right)^2 \,, 
\end{equation}
for $\tilde{T}_{\rm wall} \sim 1.7 (2.2)$, where we have referred to the 
QCD sigma candidate mass $m_\chi = m_{f_0(500)} \sim 500$ MeV $\sim 5.4 f_\pi$. 
The displacement is therefore controlled by the wall-plasma temperature and by the temperature dependence of the trace anomaly.

The wall-plasma temperature $T_{\rm wall}$ and the reheating temperature ($T_{\rm reh}$) are tied together: if the wall-plasma energy is released on a short time scale compared to the Hubble time at this moment, then we would have $T_{\rm reh}\sim T_{\rm wall}$. 
The universe should not be eternally supercooled, 
which implies $T_{\rm wall}\lesssim T_c$~\footnote{The precise value of $T_{\rm reh}$ also needs a concrete dark (QCD) sector setup which transfers  
the supercooling transition nature into the QCD sector. Still, the order of the size of $T_{\rm reh}$ has to be on the QCD scale, otherwise the supercooling cannot be shared with the QCD sector. }.  
When referring to the same lattice QCD result as above, we have $\tilde T_{\rm wall}\lesssim 1.7$. 
Conservatively, when the scenario simply follows $\tilde T_{\rm reh}\sim\tilde T_{\rm wall}$, QCD-like theories thus generically predict~\footnote{When $T_{\rm wall}$ gets as low as $\sim 130$ MeV, which is the lowest $T$-data on the trace anomaly in the literature~\cite{HotQCD:2014kol}, then the trace anomaly becomes smaller by about factor of 1/2. Taking into account the explicit $T_{\rm wall}$ dependence on $j_\sigma$, which goes like $\sim T^4_{\rm wall}$, then we would have $\delta\tilde\chi_0  \sim 0.16 \times  \left( \frac{5.4}{\tilde{m}_\chi}  \right)^2$. } 
\begin{equation}
\delta\tilde\chi_0  
\lesssim 0.65 \times \left( \frac{5.4}{\tilde{m}_\chi}  \right)^2 \,. 
\label{eq:delta_chi_estimate}
\end{equation} 
This bound can be consistent with the thin-wall realization of the created bubble wall~\footnote{This consistency is still subject to details of a dark sector scenario which could be attributed for realization of the supercooling phase transition in the QCD sector. For instance, if the dark sector is like a QCD setup where the dark sigma dilaton undergoes a supercooling transition shared with the QCD sector, the bubble wall formation can be controlled by this dark sector vacuum transition. When the dark sigma can roll faster down to its true vacuum, starting close enough to the false vacuum, the created bubble would then be of thin-wall form, even if the QCD-sector sigma is displaced still away from its true vacuum. In that case, the thin-wall condition would not necessarily imply $\delta \tilde{\chi}_0 \ll 1$. At any rate, however, the upper bound in Eq.~\eqref{eq:delta_chi_estimate} would be applicable solely due to the condition of non-eternal supercooling scenario.   
}, under which the assumption of the presence of the plasma-induced chiral chemical potential contributions in Eq.~\eqref{eq:S_mu5_eff} has also been made.


With the initial condition~\eqref{eq:initial_conditions} and the overdamped roll~\eqref{eq:chi_overdamped}, the time evolution of the dilaton is
\begin{equation}
\tilde\chi(\tilde t) = 1 + \delta\tilde\chi_0\,e^{-\tilde\Gamma_\chi\tilde t},
\label{eq:sigma_solution}
\end{equation}
The dilaton is thus almost non-oscillatory and decays on a time scale $1/\tilde\Gamma_\chi$. The deviation of the dilaton from its vacuum is
\begin{equation}
\delta\tilde\chi(t) \equiv \tilde\chi(t) - 1 = \delta\tilde\chi_0\,e^{-\tilde\Gamma_\chi\tilde t}.
\label{eq:dsigma_definition}
\end{equation}
This is the source that enters the boundary equation in Sec.~\ref{sec:boundary_equation}.

\section{The Baryon Number Asymmetry}
\label{sec:master_formula}

We now establish the structural result that controls the calculation: the baryon number of the Skyrme model is a total derivative, so all bulk contributions to the fluctuation-induced baryon number vanish identically, and the leading nontrivial contribution is a boundary term, third order in the boundary deviation $\delta F_\infty$.

Decomposing $F=F_{\rm bg}+\tilde F$ and using $F_{\rm bg}(0)=\pi$, $\tilde F(0)=0$, $F_{\rm bg}(\infty)=0$, $\tilde F(\infty)=\delta F_\infty$, 
from Eq.~\eqref{eq:dimensionless_baryon_number} we obtain
\begin{equation}
B = -1 + \frac{1}{\pi}\left[\delta F_\infty - \frac12\sin 2\delta F_\infty\right] . 
\label{eq:B_expanded}
\end{equation}
For small $\delta F_\infty$, we have 
\begin{equation}
\delta B \equiv B+1 = \frac{2}{3\pi}\,\delta F_\infty^3 + \mathcal O(\delta F_\infty^5) .
\label{eq:dB_third_order}
\end{equation}

The baryon number density is $n_B = \delta B \cdot n_{\rm Sk}$, where $n_{\rm Sk}$ is the net skyrmion density, which is $\sim  m_\pi^3 $,  and the yield is thus evaluated by using 
the formula in Eq.~\eqref{eq:dB_third_order} as 
\begin{equation}
Y_B = \frac{n_B}{s} 
= \frac{\delta B \cdot n_{\rm sk}}{s} 
= \frac{15}{\pi^3}\,\frac{\delta F_\infty^3\,n_{\rm Sk}}{g_{*s}\tilde T_{\rm reh}^3}. 
\label{eq:YB_master_main}
\end{equation}
Here we have applied the thermal entropy density at $T=T_{\rm reh} \lesssim T_c$, $ s=(2\pi^2/45)g_{*s} T_{\rm reh}^3$, in which $g_{*s} \sim 14$ around that temperature~\cite{ParticleDataGroup:2022pth}. 
This $Y_B$ or $\delta B$ should be gone when 
no CP violation is realized even in the presence of the out-of-equilibrium 
dilaton roll. This counterpart is supplied by the plasma-induced 
chiral chemical potential $\mu_5$, as has been formulated in Eq.\eqref{eq:S_mu5_eff}, which acts as a ``CP-violation" by 
splitting the skyrmion and anti-skyrmion numbers to dynamically leave the net asymmetry, as will be addressed below.

\subsection{The Boundary Equation for the Skyrmion Fluctuation}
\label{sec:boundary_equation}

The boundary deviation $\delta F_\infty$ relevant to $\delta B$ in
Eq.~\eqref{eq:dB_third_order} can be read from the asymptotic value of
$\tilde F$ at $\tilde r\to\infty$ as
\begin{equation}
  \tilde F(\tilde t,\tilde r\to\infty)=\delta F_\infty(\tilde t)\,.
  \label{eq:dF_infinity_def}
\end{equation}
We start from the equation of motion for $F$ derived from
Eq.~\eqref{eq:dimensionless_lagrangian}.  By keeping only the terms that
survive at large $\tilde r$, one obtains
\begin{equation}
  \tilde\chi^2\left[
    \partial_{\tilde t}^2F
    -\partial_{\tilde r}^2F
    -\frac{2}{\tilde r}\partial_{\tilde r}F
    +\frac{\sin 2F}{\tilde r^2}
  \right]
  +2\tilde\chi(\partial_{\tilde t}\tilde\chi)\partial_{\tilde t}F
  +\tilde m_\pi^2\tilde\chi^a\sin F
  +\tilde{\mathcal S}_{\tilde\mu_5}^{\rm eff}[F](\tilde r,\tilde t)
  \approx 0\,,
  \label{eq:F_eom}
\end{equation}
where $\tilde{\mathcal S}_{\tilde\mu_5}^{\rm eff}[F]$ denotes the
dimensionless $F$-odd source induced by
$\tilde{\mathcal L}_{\tilde\mu_5}^{\rm eff}$ in
Eq.~\eqref{eq:S_mu5_eff}.  The Skyrme term ($\propto 1/e^2$) in
Eq.~\eqref{eq:dimensionless_lagrangian} gives a further contribution
suppressed at large $\tilde r$ by additional powers of $1/\tilde r$.

At $\tilde r\to\infty$ the background and its gradients vanish,
$F_{\rm bg},\partial_{\tilde r}F_{\rm bg}\to 0$, and the fluctuation becomes
spatially uniform, $\tilde F(\tilde r,\tilde t)\to\delta F_\infty(\tilde t)$,
$\partial_{\tilde r}\tilde F\to 0$.  Consequently, the $c_{12}$ contribution in
Eq.~\eqref{eq:S_mu5_eff}, which is proportional to
$\dot F(\partial_r F)^2$, vanishes at the boundary, while the $c_{30}$
contribution survives through the time derivatives of $\delta F_\infty$.
Defining the asymptotic $\mu_5$-induced source by
\begin{equation}
  \tilde{\mathcal S}_{\tilde\mu_5,\infty}^{\rm eff}(\tilde t)
  \equiv
  \lim_{\tilde r\to\infty}
  \tilde{\mathcal S}_{\tilde\mu_5}^{\rm eff}[F](\tilde r,\tilde t)\,,
  \label{eq:Smu5_boundary_def}
\end{equation}
the variation of the $c_{30}$ term in Eq.~\eqref{eq:S_mu5_eff} gives the
explicit boundary contribution
\begin{equation}
  \tilde{\mathcal S}_{\tilde\mu_5,\infty}^{\rm eff}(\tilde t)
  =
  3\,\tilde\mu_5\,c_{30}\,
  \partial_{\tilde t}
  \!\left[
    \left(\partial_{\tilde t}\delta F_\infty(\tilde t)\right)^2
  \right]
  +O\!\left(\tilde\mu_5\,\delta F_\infty^2\,(\partial_{\tilde t}\delta F_\infty)^2\right)\,, 
  \label{eq:Smu5_boundary_explicit}
\end{equation}
where $c_{30}$ reads $c_{30} = c_{\rm NDA}$ in Eq.~\eqref{eq:c_NDA}. 
Thus, at $\tilde r\to\infty$, Eq.~\eqref{eq:F_eom} reduces to
\begin{equation}
  \tilde\chi^2\,\partial_{\tilde t}^2\delta F_\infty
  +2\tilde\chi(\partial_{\tilde t}\tilde\chi)\partial_{\tilde t}\delta F_\infty
  +\tilde m_\pi^2\tilde\chi^a\sin\delta F_\infty
  +\tilde{\mathcal S}_{\tilde\mu_5,\infty}^{\rm eff}(\tilde t)
  \approx 0\,.
  \label{eq:F_eom_boundary}
\end{equation}

Linearizing Eq.~\eqref{eq:F_eom_boundary} in the small boundary deviation
$\delta F_\infty$ and in $\delta\tilde\chi$, while keeping the
$\mu_5$-dependent boundary source explicitly, we obtain
\begin{equation}
  \partial_{\tilde t}^2(\delta F_\infty)
  +\tilde m_\pi^2\,\delta F_\infty
  +\tilde{\mathcal S}_{\tilde\mu_5,\infty}^{\rm eff}(\tilde t)
  \approx
  -2\,\partial_{\tilde t}(\delta\tilde\chi)\,
    \partial_{\tilde t}(\delta F_\infty)
  -\tilde m_\pi^2\,(a-2)\,\delta\tilde\chi\,\delta F_\infty\,.
  \label{eq:dF_driven}
\end{equation}
The first term on the right-hand side is the dilaton-driving term, and the
second is a subdominant correction from the pion mass term, suppressed by
$\tilde m_\pi^2/\tilde m_\chi^2\ll 1$.  Dropping this pion-mass correction, we
approximate Eq.~\eqref{eq:dF_driven} as
\begin{equation}
  \partial_{\tilde t}^2(\delta F_\infty)
  +\tilde m_\pi^2\,\delta F_\infty
  +\tilde{\mathcal S}_{\tilde\mu_5,\infty}^{\rm eff}(\tilde t)
  \approx
  -2\,\partial_{\tilde t}(\delta\tilde\chi)\,
    \partial_{\tilde t}(\delta F_\infty)\,.
  \label{eq:dF_driven_approx}
\end{equation}
Substituting the transient-damping solution for $\delta\tilde\chi(\tilde t)$ in
Eq.~\eqref{eq:dsigma_definition} into Eq.~\eqref{eq:dF_driven_approx}, we find
\begin{equation}
  \partial_{\tilde t}^2(\delta F_\infty)
  +\tilde m_\pi^2\,\delta F_\infty
  +\tilde{\mathcal S}_{\tilde\mu_5,\infty}^{\rm eff}(\tilde t)
  \approx
  2\delta\tilde\chi_0\,\tilde\Gamma_\chi\,
  e^{-\tilde\Gamma_\chi\tilde t}\,
  \partial_{\tilde t}(\delta F_\infty)\,.
  \label{eq:dF_driven_final}
\end{equation}

The explicit $\mu_5$-dependent boundary source in
Eqs.~\eqref{eq:F_eom_boundary}--\eqref{eq:dF_driven_final} should be kept in
the boundary equation.  Its instantaneous irrelevance, however, is immediate at
the quasi-static tunneling exit: with the initial condition
$\partial_{\tilde t}\delta F_\infty(0)=0$, or, more generally,
$\partial_{\tilde t}F(\tilde r,0)=0$,
Eq.~\eqref{eq:Smu5_boundary_explicit} gives
\begin{equation}
  \tilde{\mathcal S}_{\tilde\mu_5,\infty}^{\rm eff}(0)=0\,.
  \label{eq:Smu5_boundary_t0}
\end{equation}
Therefore, the local asymptotic $\mu_5$ source does not initiate the
$\mu_5$-odd boundary contribution at $\tilde t=0$.  Nevertheless, this does not
mean that $\delta F_\infty^{(\mu_5)}$ remains identically zero at later times.
During the dilaton roll, the common profile develops nonzero
$\partial_{\tilde t}F^{(0)}$ in the bulk/core region, where the $c_{12}$
contribution in Eq.~\eqref{eq:S_mu5_eff} is active.  The resulting
bulk-generated $F$-odd contribution is transmitted to $\tilde r\to\infty$ through
the global bulk-to-boundary matching of the solution, so that
$\delta F_\infty^{(\mu_5)}(\tilde t)$ can become nonzero for $\tilde t>0$ even
though the instantaneous local boundary source vanishes at $\tilde t=0$.

We now introduce the skyrmion and anti-skyrmion boundary values and derive their 
equation of motion.  
To linear order in $\tilde\mu_5$, we are allowed to 
write those two bulk profiles as 
\begin{equation}
  F_{\rm sk}(\tilde r,\tilde t)
  =
  F^{(0)}(\tilde r,\tilde t)+\delta F^{(\mu_5)}(\tilde r,\tilde t)\,,
  \qquad
  F_{\overline{\rm sk}}(\tilde r,\tilde t)
  =
  -F^{(0)}(\tilde r,\tilde t)+\delta F^{(\mu_5)}(\tilde r,\tilde t)\,,
  \label{eq:F_sk_ask_bulk}
\end{equation}
where $F^{(0)}$ is the common $\mu_5$-even profile and $\delta F^{(\mu_5)}$ is
the $O(\tilde\mu_5)$ $F$-odd contribution.  Their asymptotic boundary values are
then
\begin{align} 
  \delta F_{\infty}^{\rm sk}(\tilde t)
  & \equiv
  \lim_{\tilde r\to\infty}F_{\rm sk}(\tilde r,\tilde t)
  =
  \delta F_\infty^{(0)}(\tilde t)+\delta F_\infty^{(\mu_5)}(\tilde t)\,,
\notag\\ 
  \delta F_{\infty}^{\overline{\rm sk}}(\tilde t)
  & \equiv
  \lim_{\tilde r\to\infty}F_{\overline{\rm sk}}(\tilde r,\tilde t)
  =
  -\delta F_\infty^{(0)}(\tilde t)+\delta F_\infty^{(\mu_5)}(\tilde t)\,,  
  \label{eq:F_sk_ask_boundary}
\end{align}
in which $\delta F_\infty^{(0)} \gg \delta F_\infty^{(\mu_5)}$. 
The physical $\mu_5$-induced asymmetry is therefore isolated by
\begin{equation}
  \delta F_{\infty}^{\rm asy}(\tilde t)
  \equiv
  \frac{
    \delta F_{\infty}^{\rm sk}(\tilde t)
    + \delta F_{\infty}^{\overline{\rm sk}}(\tilde t) 
  }{2} 
  =
  \delta F_\infty^{(\mu_5)}(\tilde t)\,.
  \label{eq:Fasy_def}
\end{equation}
(Equivalently, if one defines the anti-skyrmion boundary magnitude with the
opposite sign convention, this is the same as
$|\delta F_{\infty}^{\rm sk}|-|\delta F_{\infty}^{\overline{\rm sk}}|$ in the small-deviation
regime where the common amplitude dominates that sign convention.)

The boundary equations for the two sectors follow from the $\tilde r\to\infty$
limit of Eq.~\eqref{eq:F_eom}. Thus, to linear order in the boundary
deviations and to $O(   \tilde\mu_5 \cdot c_{\rm NDA})$, we find 
\begin{align}
 & \partial_{\tilde t}^2 \delta F_{\infty}^{\rm sk}
  +\tilde m_\pi^2 \delta F_{\infty}^{\rm sk}
  +\tilde{\mathcal S}_{\tilde\mu_5,\infty}^{\rm eff}(\tilde t; \delta F_\infty^{\rm sk},\delta F_\infty^{\overline{\rm sk}})
  + 2\,\partial_{\tilde t}(\delta\tilde\chi)\,
    \partial_{\tilde t} \delta F_{\infty}^{\rm sk} 
    \approx 0 \,,
  \label{eq:boundary_sk}
  \\
&  \partial_{\tilde t}^2 \delta F_{\infty}^{\overline{\rm sk}}
  +\tilde m_\pi^2 \delta F_{\infty}^{\overline{\rm sk}}
  + \tilde{\mathcal S}_{\tilde\mu_5,\infty}^{\rm eff}(\tilde t; \delta F_\infty^{\rm sk},\delta F_\infty^{\overline{\rm sk}})
  + 2\,\partial_{\tilde t}(\delta\tilde\chi) \,
    \partial_{\tilde t} \delta F_{\infty}^{\overline{\rm sk}} \approx 0 
    \,.
  \label{eq:boundary_ask}
\end{align}
Here the pion-mass modulation term proportional to $(a-2)\delta\tilde\chi$ has
been dropped for brevity, as in Eq.~\eqref{eq:dF_driven_approx}; its inclusion
is straightforward and does not alter the $\mu_5$-source structure. 

\subsection{The Net Asymmetry}
\label{sec:benchmarks}

By making the subtraction form of the formula in Eq.~\eqref{eq:dB_third_order} taking into account the net $F$-number contribution, we evaluate the net baryon number $\delta B_{\rm net}$. At the leading nontrivial order of the small enough $\delta F_\infty^{(\mu_5)} ( = {\cal O}(\tilde \mu_5 \cdot c_{\rm NDA}))$, it takes the form 
\begin{equation}
\delta B_{\rm net} = \frac{2}{3\pi}\left[(\delta F_\infty^{\rm sk})^3 +  (\delta F_\infty^{\overline{\rm sk}})^3\right]
\approx \frac{4}{\pi}\,(\delta F_\infty^{(0)})^2\,\delta F_\infty^{\rm asym} \,, 
\label{eq:dB_net}
\end{equation} 
where we have used Eq.~\eqref{eq:Fasy_def}. The relative plus sign in defining the net number here is consistent with the intrinsic negative sign of $\delta F_\infty^{\overline{\rm sk}}$ originated from the background profile of the anti-skyrmion mirror to the skyrmion one for the small fluctuation regime: it gives zero when the time-dependent fluctuations are dropped because of the $B$ number conservation at the background level, $B_{\rm net}|_{\rm bg} \propto (- 1)^3 + 1^3=0$ (see also Eq.~\eqref{eq:F_sk_ask_bulk}).   
Then, the net yield is given as 
\begin{align}
    Y_B^{\rm net} = \frac{\delta B_{\rm net} \cdot n_{\rm sk}}{s}\Bigg|_{n_{\rm sk}\sim m_\pi^3} 
    \sim 0.7 \times (\delta F_\infty^{(0)})^2\,\delta F_\infty^{\rm asym} \cdot \left( \frac{1}{\tilde{T}_{\rm reh}} \right)^3 
    \,. \label{eq:YB-final}
\end{align}

\subsubsection{Initial condition for the common boundary deviation.}

As in Eq.~\eqref{eq:initial_conditions}, at the tunneling exit, the dilaton is taken to be displaced at rest, hence the skrymion and anti-skrymion profiles are also stationary: 
\begin{equation}
  \tilde{\chi}(0)=1+\delta\tilde{\chi}_0\,,
  \qquad
  \partial_{\tilde t}\tilde{\chi}(0)=0\,,
  \qquad
  \partial_{\tilde t}F(\tilde r,0)=0\,.
  \label{eq:ini}
\end{equation}
Writing
\begin{equation}
  F(\tilde r,0)=F_{\rm bg}(\tilde r)+\delta F^{(0)}(\tilde r,0)\,,
  \qquad
  \delta F_\infty^{(0)}(0)\equiv \lim_{\tilde r\to\infty}\delta F^{(0)}(\tilde r,0)\,,
\end{equation}
and taking the static limit of Eq.~\eqref{eq:F_eom} at $\tilde t=0$, one has
\begin{equation}
  \left(1+\delta\tilde{\chi}_0\right)^2
  \left[
    -\partial_{\tilde r}^2F-\frac{2}{\tilde r}\partial_{\tilde r}F
    +\frac{\sin 2F}{\tilde r^2}
  \right]
  +\tilde m_\pi^2\left(1+\delta\tilde{\chi}_0\right)^a\sin F
  =0\, .
\end{equation}
Linearizing to $\mathcal O(\delta\tilde\chi_0,\delta F^{(0)})$ and using the
background equation~\eqref{eq:bg_eom}, i.e.
\begin{equation}
  -\partial_{\tilde r}^2F_{\rm bg}
  -\frac{2}{\tilde r}\partial_{\tilde r}F_{\rm bg}
  +\frac{\sin 2F_{\rm bg}}{\tilde r^2}
  = -\tilde m_\pi^2\sin F_{\rm bg}\,,
\end{equation}
gives the static source equation
\begin{equation}
  \left[
    -\partial_{\tilde r}^2-\frac{2}{\tilde r}\partial_{\tilde r}
    +\frac{2\cos 2F_{\rm bg}(\tilde r)}{\tilde r^2}
    +\tilde m_\pi^2\cos F_{\rm bg}(\tilde r)
  \right]\delta F^{(0)}(\tilde r,0)
  =
  (2-a)\,\delta\tilde{\chi}_0\,\tilde m_\pi^2\,\sin F_{\rm bg}(\tilde r)\, .
  \label{eq:dF0_static_source}
\end{equation} 
With $\delta F^{(0)}(0,0)=0$, the analytic initial boundary value is thus evaluated as 
\begin{equation}
  \delta F_\infty^{(0)}(0)
  =
  - (2-a)\,\delta\tilde{\chi}_0
  \int_0^\infty d\tilde r\,\tilde r\,e^{-\tilde m_\pi \tilde r}\,
  \sin F_{\rm bg}(\tilde r)\,,
  \qquad
  \partial_{\tilde t}\delta F_\infty^{(0)}(0)=0\, .
  \label{eq:dF0_infty_initial}
\end{equation}
Thus, the initial common
boundary deviation is fixed linearly by $\delta\tilde\chi_0$. 
The numerical value of $\delta F_\infty^{(0)}(0)$ (with $a=1$) is computed to be 
\begin{align}
 \delta F_\infty^{(0)}(0) \approx 6.7 \times 10^{-3} \cdot  \left(\frac{\delta \tilde{\chi}_0}{0.1}\right) 
 \,. \label{eq:ini-val}
\end{align}

\subsubsection{The time evolution of the net asymmetry}

\begin{figure}[tbp]
\centering
\includegraphics[width=0.9\textwidth]{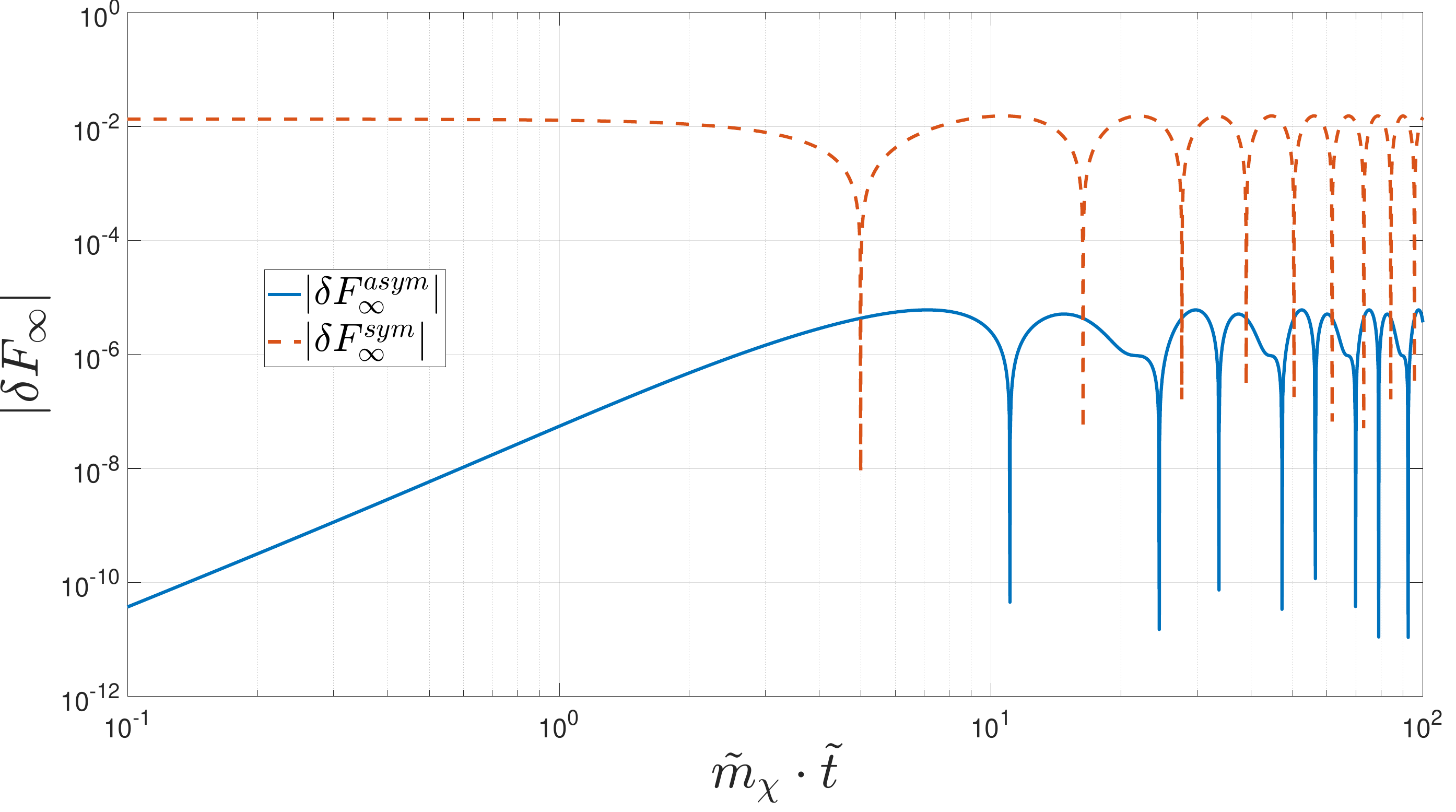}
\caption{
The time evolution of the symmetric and anti-symmetric parts of the skyrmion and anti-skyrmion profiles, which follow from Eq.~\eqref{eq:dF_driven_final}, Eqs.~\eqref{eq:boundary_sk}, and~\eqref{eq:boundary_ask} coupled to the dilaton solution in Eq.~\eqref{eq:dsigma_definition}, together with the initial condition given in Eqs.~\eqref{eq:ini}, \eqref{eq:ini-val}. 
The used reference inputs are: 
$\tilde{m}_\pi = 1.5; \tilde{m}_\chi = \tilde{\Gamma}_\chi = 5.4;
a=1; 
\tilde{\mu}_5 = 1; 
c_{\rm NDA} = 1/(4\pi)^2; 
\delta \tilde{\chi}_0 = 0.4; 
\delta \dot{\tilde{\chi}}(0) = 0; 
\delta F_\infty^{\text{sym}}(0) = 0.024; 
\delta \dot{F}_\infty^{\text{sym}}(0) =0; 
\delta F_\infty^{\text{asym}}(0)=0; 
\delta \dot{F}_\infty^{\text{asym}}(0) =0 
$. 
The successive big drops have been generated by 
intrinsic-background pion harmonic oscillation, which ideally make the amplitude pulled down to 0, but currently down to still finite because of the numerical accuracy.     
\label{fig:deltaF}}
\end{figure}

By solving Eq.~\eqref{eq:dF_driven_final}, Eqs.~\eqref{eq:boundary_sk},  and~\eqref{eq:boundary_ask} coupled to the dilaton solution in Eq.~\eqref{eq:dsigma_definition}, together with the initial condition given in Eqs.~\eqref{eq:ini}, \eqref{eq:ini-val}, we now estimate the net asymmetry $Y_B$ in Eq.~\eqref{eq:YB-final} together with the individual symmetric and anti-symmetric components, $\delta F_\infty^{\rm sym} = | \delta F_\infty^{(0)}|$ and the asymmetric part $|\delta F_\infty^{\rm asy}|$.  
Figure~\ref{fig:deltaF} shows the time evolution of the common component, denoted as $\delta F_\infty^{\rm sym} = | \delta F_\infty^{(0)}|$ (blue curve) and the asymmetric part $|\delta F_\infty^{\rm asy}|$ (orange curve).

See the orange curve in Fig.~\ref{fig:deltaF}. 
Since the contamination from the asymmetric part arising from the $\mu_5$ term, 
is small enough due to $\delta F^{\rm sym}_\infty \gg \delta F^{\rm asym}_\infty$, 
the symmetric part $\delta F_\infty^{\rm sym}$ well-approximately goes like a harmonic oscillation with the frequency $\tilde{m}_\pi$, in which the pumping term (the right-hand side of Eq.~\eqref{eq:dF_driven_final}) and the $\mu_5$-source term 
(the $\tilde{\cal S}_{\mu_5, \infty}^{\rm eff}$ term in the left-hand side) 
are almost negligibly small as long as $\delta \tilde{\chi}_0 \ll 1$ 
and $\tilde{\mu}_5 \cdot c_{\rm NDA} \ll 1$.

In contrast, the asymmetric part $\delta F_\infty^{\rm asym}$ (blue curve) is generated nonlinearly 
as time evolves, due to the driving source of the nonlinear $\mu_5$ term in Eqs.~\eqref{eq:boundary_sk} and~\eqref{eq:boundary_ask}. 
This growth essentially becomes less operative when the dilaton starts to settle around 
the true vacuum due to the strong friction $\tilde{\Gamma}_\chi$, which approximately 
happens when $\tilde{\Gamma}_\chi \cdot \tilde{t}\, (\sim \tilde{m}_\chi \cdot \tilde{t}) \sim {\cal O}(1)$ (more precisely at $\sim 10$ as read off from the plot). 
Passing this production regime ($\tilde{m}_\chi \cdot \tilde{t} \gtrsim 10$), the asymmetry generation is terminated and its time evolution turns to 
the harmonic oscillation of the pions, in the same way as the symmetric part $\delta F_\infty^{\rm sym}$. This is the intrinsic oscillation, which has nothing to do with 
the baryon number violation, so is merely interpreted as the background contribution against the signal asymmetry production: when a time average over, say, the pion oscillation period or the Hubble volume, is prescribed, this intrinsic background can be removed out from the signal.

\begin{figure}[tbp]
\centering
\includegraphics[width=0.9\textwidth]{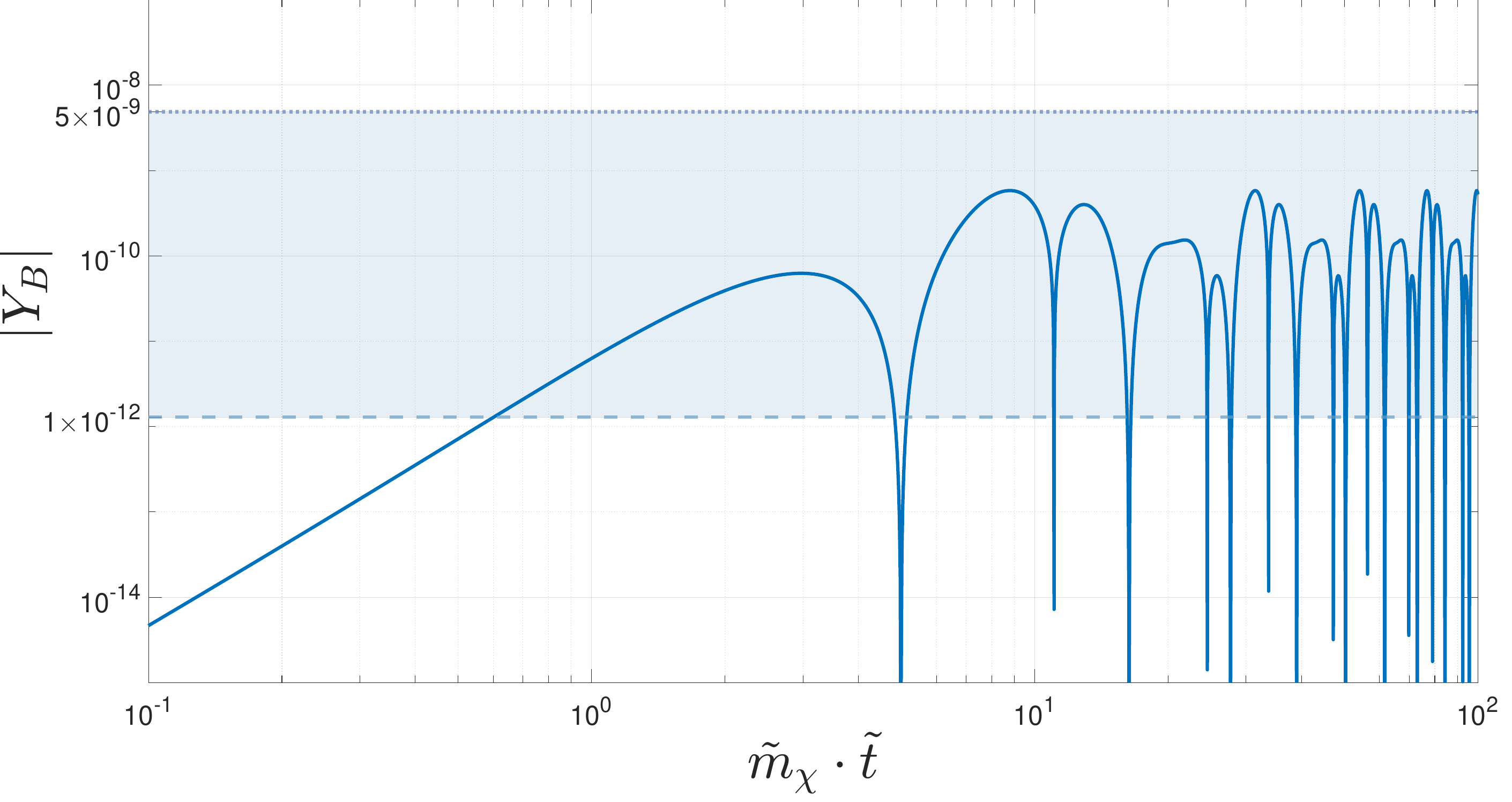}
\caption{
The net yield $Y_B$ in Eq.~\eqref{eq:YB-final} as a function of the normalized time $\tilde{m}_\chi \cdot \tilde{t}$. 
The blue curve has been created by using the same inputs values as in Fig.~\ref{fig:deltaF},  with 
$\tilde{T}_{\rm reh} = 1$ conservatively taken. 
The horizontal shaded band corresponds to the variation of the initial displacement of 
$\delta \tilde{\chi}_0$ in a range of $0.1$ - $0.6$, which makes the different 
$\delta F_\infty^{\rm sym}(0) = |\delta F_\infty^{(0)}(0)|$ following Eq.~\eqref{eq:ini-val}. 
The observed feature of the intrinsic-background pion oscillation is identical to the one seen in Fig.~\ref{fig:deltaF} (for more on the discussion, see the text).    
\label{fig:yield}}
\end{figure}

In Fig.~\ref{fig:yield}, the time evolution of the net yield $Y_B^{\rm net}$ in Eq.~\eqref{eq:YB-final} is plotted. 
The phase of the intrinsic-background pion harmonic oscillation is reached early compared to the case of the asymmetric part in Fig.~\ref{fig:deltaF}, which is simply due to 
the multiplication by the symmetric part. 
We see that the signal can reach the desired amount of baryon asymmetry when $\delta \tilde{\chi}_0 \sim 0.4$, within the supercooling-reheating consistency bound in Eq.~\eqref{eq:delta_chi_estimate}. 
Generically, the produced yield is predicted to be 
\begin{align}
 Y_B^{\rm net} \sim 10^{-12} - 10^{-9} \,, \qquad {\rm for}  \qquad 
 \delta \tilde{\chi}_0 = 0.1 - 0.6 
\,, 
\end{align}
which has been indicated by the horizontal shaded band in Fig.~\ref{fig:yield}.



\section{Conclusion}
\label{sec:conclusion}

We have presented a proof-of-principle mechanism for topological baryon number generation in a skyrmion model with a dilaton underlied by QCD-like theories. The baryon number is generated by the time evolution of the background dilaton field, driven by the supercooled phase transition, and it is carried by the topological baryon current of the Skyrme model. The mechanism is formulated in a scale-invariant, dimensionless framework, applicable to any strongly coupled theory with a skyrmion-like soliton.

The proposed mechanism consists of three essential features. 
i) the baryon-number violation is boundary: the bulk baryon number of the Skyrme model is an exact total derivative and vanishes identically, so the leading nontrivial contribution is the boundary term. The boundary condition of the pion field is made time-dependent by the rolling dilaton, and the flux through the boundary makes the winding number non-conserved. No additional baryon-number-violating operator is required; ii) the CP violation is supplied by the chiral chemical potential $\mu_5$. It is expected to be present in the early universe as a chiral imbalance. The $\mu_5$ contribution separates the skyrmion and anti-skrymion profiles when evolves in time at the boundary $r \to \infty$. This provides the dynamical asymmetry generation after the sigma dilaton starts to roll down;  
iii) the out-of-equilibrium condition is induced by the pre- or reheating dynamics of the dilaton--skyrmion system, and is therefore present in any QCD-like theory with a supercooled chiral transition. 
The generated baryon number is not subject to washout once the time evolution of the dilaton stops, because the $B$-violation is topological and the residual flux is exponentially small.

Several steps would be needed to turn this proof-of-principle study into a precision calculation. These include: a microscopic derivation of the thin-wall plasma-induced $\mu_5$-dependent effective operators (including their hermitian form, $F$-parity, and coefficients) in the nonequilibrium wall background; a first-principles calculation of wall-plasma temperature; a detailed model of the supercooling transition and of the net winding density $n_{\rm Sk}/m_\pi^3$; and a quantitative estimate of sphaleron and washout effects in the QCD and dark-sector realizations. These steps would determine whether the effective source assumed here is realized with sufficient strength and would reduce the current order-of-magnitude uncertainty to a predictive result.

The present analysis has focused on the single-dilaton model. In a QCD-like theory there is a second scalar degree of freedom, the glueball, which mixes with the sigma and could give an additional contribution to the net asymmetry. The gravitational wave signatures from the supercooling phase transition, the dilaton roll, and the reheating epoch, are another potentially observable consequence. A detailed analysis of these effects is deferred to future work. 

\section*{Acknowledgments}
We are grateful to Jimin Wang for helpful comments and discussions.
This work was supported in part by the Seeds Funding of Jilin University.

\bibliographystyle{JHEP}
\bibliography{refs}
\end{document}